\documentclass[a4paper,12pt]{article}
\usepackage[T1]{fontenc}
\usepackage{graphicx}
\usepackage{color}
\usepackage{authblk}

\usepackage{amsmath,amssymb,amsthm,booktabs,caption,natbib,newtxtext,setspace,tabularx,threeparttable}
\definecolor{mycolor}{cmyk}{0.85,0.21,0,0.06}
\usepackage[colorlinks=true,linkcolor=mycolor,filecolor=mycolor,urlcolor=mycolor,citecolor=mycolor,backref=false,driverfallback=dvipdfmx]{hyperref}
\usepackage[margin=2.3cm]{geometry}
\usepackage{microtype}

\newcolumntype{Y}{>{\raggedright\arraybackslash}X}
\setcitestyle{authoryear,round,aysep={,},yysep={,},citesep={;}}

\allowdisplaybreaks[1]

\theoremstyle{definition}
\newtheorem{proposition}{Proposition}
\numberwithin{equation}{section}

\newcommand{\FRS}{\mathrm{FRS}}
\newcommand{\FSS}{\mathrm{FSS}}
\newcommand*{\diff}{\mathop{}\!\mathrm{d}}

\def\spacingset#1{\renewcommand{\baselinestretch}{#1}\small\normalsize}
\spacingset{1}

\begin{document}

\title{\bfseries Access to Food Retail and Food Service across Japan's Municipalities\thanks{The former title of this paper was ``Food Retail and Food-Service Capacity across Japan's Municipalities.''}\\[0.45em]
  }
\author{Lei Qin\vspace{-0.35cm}\thanks{471 Ebigase, Higashi-ku, Niigata, 950-8680, Japan. Email \href{mailto:qinlei6d@unii.ac.jp}{qinlei6d@unii.ac.jp}}\\
  Faculty of International Economic Studies, University of Niigata Prefecture\\
  }
\maketitle

\begin{abstract}
This paper examines how food retail and food service differ in their spatial organization across Japan's municipalities and how establishment counts relate to geographic access. 
Using Japan's 2012, 2016, and 2021 Economic Censuses, I compare establishment counts, total persons engaged, and average labor scale at a given population. 
A 1\% reduction in administrative area is associated with 0.1425\% fewer food and beverage retail supply (FRS) establishments, compared with a smaller and less precisely estimated 0.0382\% decline for meal-oriented food-service supply (FSS). 
Baseline common-sample comparisons show statistically significant sectoral differences in the compactness gradients for establishment counts, total persons engaged, and average establishment size. 
Average persons engaged per establishment increases in both sectors, and sector-specific common-sample log decompositions show that this intensive margin offsets 85.5\% and 109.2\% of the negative count gradients in FRS and FSS, respectively. 
A separate spatial validation using point-of-interest (POI) data and population grids shows that fewer establishments can coexist with shorter resident-to-facility distances, larger nearby choice sets, and higher short-radius coverage. 
A partial-equilibrium benchmark interprets the common ``Fewer but Larger and Closer'' pattern through the trade-off between fixed operating costs and residents' travel costs. 
The results document sectoral differences in local food supply organization and establish geographic access as a complementary dimension of local food supply. 

\bigskip

\noindent {\bf Keywords.} food retail, food service, establishment size, municipal compactness, local market organization, Japan.

\bigskip

\noindent {\bf JEL classification.} L11, L81, L83, R12.

\end{abstract}

\vfill

\newpage
\doublespacing

\section{Introduction}\label{sec:introduction}

Food can be traded across regions, but households obtain it through local retail and food-service establishments. 
At a given population, local supply can be organized through many small establishments or fewer larger ones, with different implications for residents' access. 
Food retail and food service can exhibit distinct balances between establishment numbers and operating scale. 
This paper examines how these two sectors differ in their spatial organization across Japan's municipalities and how establishment organization relates to residents' geographic access. 

This paper examines food and beverage retail supply (FRS) and meal-oriented food-service supply (FSS) through establishment counts, total persons engaged, average establishment size, and size composition, using harmonized municipality-by-industry data from Japan's 2012, 2016, and 2021 Economic Censuses for 1,741 municipalities. 
Each outcome is related to population and administrative area, with prefecture and survey-wave fixed effects. 
The main comparison holds population fixed and asks how these outcomes vary with administrative area. 
I supplement the empirical analysis with a simple partial-equilibrium benchmark that provides an economic interpretation of this pattern through the trade-off between fixed operating costs and residents' travel costs. 

The main result is that establishment counts and average labor scale move in opposite directions. 
A 1\% reduction in municipal area at fixed population is associated with 0.1425\% fewer FRS establishments and 0.1488\% more persons engaged per establishment. 
For FSS, the corresponding estimates are 0.0382\% fewer establishments and 0.1208\% more persons engaged per establishment, with the count gradient estimated less precisely. 
In sector-specific common-sample log regressions, the average-scale gradient offsets 85.5\% of the negative count gradient for FRS and 109.2\% for FSS. 
Thus, total persons engaged varies much less than establishment counts in this decomposition. 
Comparable 2012–2016 size-composition estimates further show that municipalities with smaller areas have lower shares of very small establishments and higher shares of large establishments. 

A separate spatial validation combines the 2021 Economic Census, the 2020 Population Census 500-meter grid, and July 2026 Overture Maps Places. 
Census establishment counts closely correspond to the independent point-of-interest (POI) stock. 
Within the matched validation samples and industry scopes, smaller municipal areas are associated with fewer establishments but shorter population-weighted nearest distances. 
Nearby choice sets are also larger and short-radius coverage is higher. 

The paper contributes to the measurement of local food supply organization by comparing how establishment counts, labor input, and average establishment size vary with municipal spatial extent in FRS and FSS. 
The sectoral comparison establishes differences in the extensive and intensive margins, while the accounting decomposition shows how these margins largely offset in each sector. 
The separate spatial validation documents how establishment counts and geographic proximity provide complementary information about local food access. 
The partial-equilibrium benchmark provides an economic interpretation of the common count--scale--distance pattern. 

\section{Literature Review}\label{sec:literature}

The paper builds on the distinction between the number of producers and their operating scale.
In \citet{bresnahanReiss1991}, producer counts are equilibrium outcomes determined jointly by demand, fixed costs, and competition.
\citet{campbellHopenhayn2005} show that larger retail markets can also support larger establishments.
Thus, adjustment can occur through establishment entry, establishment scale, or both.
This paper applies this distinction to Japanese food retail and food service by comparing counts, total labor, average labor scale, and size composition within a common municipal design.

Food retail has organizational margins that complement establishment counts. 
\citet{ellickson2007,ellickson2013} emphasizes endogenous fixed costs and store-format competition in supermarkets, while \citet{jia2008} and \citet{holmes2011} show how chain economies and distribution networks link local entry and store-location decisions across markets. 
Quality and product availability provide further dimensions of retail organization alongside outlet counts \citep{berryWaldfogel2010,matsa2011}.
These mechanisms reinforce the distinction between establishment counts and operating scale. 

Japanese service-sector evidence makes the extensive--intensive distinction especially relevant. 
\citet{morikawa2011} documents positive density--productivity relationships in personal services, while \citet{kondoOkubo2020Selection} find that larger local markets more strongly select against small service firms. 
Historical Japanese statistics also show long-run movement toward fewer but larger food-sector establishments \citep{morikawa2017}.
\citet{qin2026local} examines the relationship between local and neighboring food retail supply and municipal population. 
The present paper instead examines establishment counts, labor scale, and geographic access conditional on population. 

A separate literature emphasizes the spatial and service dimensions of local food availability.
Food access depends on distance, transport, travel time, and nearby choice sets \citep{verPloegEtAl2009}.
In Japan, the Policy Research Institute, Ministry of Agriculture, Forestry and Fisheries (PRIMAFF) Food Accessibility Map explicitly combines store distance and car access for older residents \citep{primaffFoodAccess}.
More broadly, restaurants and retail are local consumption amenities as well as local-service industries \citep{glaeserKolkoSaiz2001,mazzolariRagusa2013,coutureHandbury2020}.
These studies motivate the distinction between operating scale and resident-facing spatial access. 
The framework in Section \ref{sec:framework} connects them through operating costs and distance, while the empirical analysis measures them separately. 

\section{A Partial-Equilibrium Benchmark}\label{sec:framework}

\subsection{Economic environment}\label{subsec:framework_environment}

Consider one food-sector component and suppress subscripts of municipality, sector, and time. 
Population $P$, spatial extent $A$, wages, and other local conditions are given. 
Let $N > 0$ denote the number of establishments using a continuous approximation. 
Let $Q > 0$ denote total retail or food-service quantity. 
Establishment $j$ supplies quantity $q_j$ and requires labor 
\begin{equation}
\ell_j = f + \nu q_j, \qquad f \geq 0, \quad \nu > 0, 
\label{eq:labor_demand}
\end{equation}
where $f$ is fixed operating labor per establishment and $\nu$ the labor required per unit of service. 
Aggregating across establishments gives $Q = \sum_j q_j$ and 
\begin{equation}
L = f N + \nu Q.
\label{eq:total_labor_demand}
\end{equation}
Average labor per establishment is
\begin{equation}
\bar \ell \equiv \frac{L}{N} = f + \nu \frac{Q}{N}.
\label{eq:average_labor_demand}
\end{equation}
Total labor $L$ consists of fixed operating labor $f N$ and variable labor $\nu Q$. 

For a given class of residential and facility layouts, assume that the local population-weighted mean nearest-facility distance is 
\begin{equation}
D(A,N) = d_0 A^{\alpha}N^{-\beta}, \qquad d_0 > 0, \quad \alpha > 0,\quad\beta > 0. 
\label{eq:theory_distance}
\end{equation}
A larger spatial extent increases distance, while more establishments reduce it. 

Let $C(N | P)$ denote the total fixed operating cost of $N$ establishments, including fixed labor costs. 
At a given population, assume $C_N > 0$ and $C_{NN} \geq 0$. 
The constant variable cost per service unit is $c_0 > 0$, including variable labor costs. 
Travel requirements are proportional to service quantity. 
The average travel cost per service unit is $\tau D(A, N)$, where $\tau > 0$ incorporates the travel requirement and cost per unit distance. 

Let $q = Q / P$ denote consumption per resident. 
Under quasi-linear preferences, inverse demand $p(q)$ measures marginal willingness to pay, with $p'(q) < 0$. 
Thus, gross consumption benefits per resident are
$\int_0^q p(x) \, \diff x$. 

A social planner chooses service quantity $Q$ and establishment number $N$ to maximize total consumption benefits net of operating and travel costs,
\begin{equation}
\max_{Q,N > 0} \left\{ P \int_0^{Q / P} p(x) \, \diff x - C(N | P) - c_0 Q - \tau QD(A,N) \right\}. 
\label{eq:allocation_benchmark}
\end{equation}
The first term sums consumption benefits across residents. 
The remaining terms are fixed operating costs, variable service costs, and residents' total travel costs. 
Additional establishments shorten travel distances but incur additional fixed costs. 

At an interior optimum, the first-order condition for service quantity is
\begin{equation}
p(Q / P) = c_0 + \tau D(A,N).
\label{eq:quantity_foc}
\end{equation}
The first-order condition for the establishment number is
\begin{equation}
C_N(N | P) = - \tau Q \frac{\partial D(A, N)}{\partial N} = \tau Q \beta \frac{D(A, N)}{N}.
\label{eq:establishment_foc}
\end{equation}
The quantity condition equates marginal willingness to pay with the production and travel costs of an additional service unit. 
The establishment condition equates the marginal fixed operating cost with the aggregate travel-cost saving from an additional establishment. 
Assume that the local distance elasticity of service demand satisfies 
\begin{equation}
\varepsilon \equiv - \left. \frac{\partial\log Q}{\partial \log D}\right|_{P} \in[0, 1), 
\label{eq:distance_demand_elasticity}
\end{equation}
where $\varepsilon = 0$ is the locally fixed-demand limit. 

\subsection{Establishment number, scale, and distance}\label{subsec:framework_predictions}

Let $x\equiv-\log A$, so that an increase in $x$ represents a smaller spatial extent at a given population.
Along the interior benchmark allocation, define
\begin{equation}
\kappa_Y^* \equiv \frac{\diff\log Y^*}{\diff x}
\end{equation}
for $Y \in \{ N, Q, D, L, \bar{\ell} \}$, holding population and the other local conditions fixed. 

\begin{proposition}[Establishment number, labor scale, and distance]\label{prop:local_organization}
Under the assumptions above, a smaller spatial extent at fixed population is associated with fewer establishments, larger average labor scale, and shorter mean nearest-facility distance in the benchmark allocation. 
\begin{equation}
\kappa_N^* < 0, \qquad \kappa_{\bar{\ell}}^* > 0, \qquad \kappa_D^* < 0. 
\label{eq:main_prediction}
\end{equation}
\end{proposition}

Appendix \ref{app:benchmark_derivation} gives the proof. 
A smaller spatial extent lowers the distance-saving benefit of an additional establishment. 
Under the demand condition in Equation \eqref{eq:distance_demand_elasticity}, the optimal establishment count decreases as spatial extent shrinks. 
The remaining establishments serve more demand per outlet and use more labor on average. 
The direct reduction in distance dominates the effect of fewer establishments. 

The response of total labor depends on its fixed and variable components.
Holding $f$ and $\nu$ constant, differentiating
Equation \eqref{eq:total_labor_demand} at the benchmark allocation gives
\begin{equation*}
\diff\log L^* = \frac{f N^*}{L^*} \diff \log N^* + \frac{\nu Q^*}{L^*} \diff \log Q^*. 
\end{equation*}
Let $\omega = f N^* / L^* \in [0,1)$ denote the fixed operating labor share, 
so that $1 - \omega = \nu Q^* / L^*$. 
Differentiating with respect to $-\log A$ yields
\begin{equation}
\kappa_L^* = \omega \kappa_N^* + (1-\omega)\kappa_Q^*. 
\label{eq:theory_total_labor}
\end{equation}
Shorter distances weakly increase service demand, $\kappa_Q^* = -\varepsilon \kappa_D^* \geq 0$. 
Fewer establishments reduce fixed operating labor, while additional service demand raises variable labor. 
The balance between these changes determines whether total labor increases, decreases, or remains unchanged. 

Establishment counts still contain information about geographic access conditional on spatial extent. 
At a given spatial extent, Equation \eqref{eq:theory_distance} implies $D_N < 0$. 
This is a different comparison from Proposition \ref{prop:local_organization}, which allows both area and establishment numbers to vary. 
The two comparisons explain why more establishments can predict better access within given spatial conditions, yet fewer establishments can coexist with better access across different spatial conditions. 

\section{The Data}\label{sec:data}

\subsection{Economic Census and industry scope}\label{subsec:industry_scope}

The analysis combines municipality-by-industry repeated cross-sections from the 2012, 2016, and 2021 Economic Census for Business Activity \citep{statisticsBureau2012EconomicCensus,statisticsBureau2016EconomicCensus,statisticsBureau2021EconomicCensus}.
Records are harmonized to the 2020 boundary system, yielding 1,741 municipalities in each census wave. 
The 23 Tokyo special wards are retained separately. 
The aggregate special-ward record and subordinate wards of other designated cities are excluded. 
The 2012, 2016, and 2021 Census outcomes are matched to population and administrative area from the 2010, 2015, and 2020 Population Censuses, respectively \citep{japanPopulationCensus2010,japanPopulationCensus2015,japanPopulationCensus2020}. 

FRS and FSS are constructed from counts of private establishments and persons engaged. 
The broad baseline uses the official groups in Table \ref{tab:industry_scope}. 
FRS covers food and beverage retailers in major group 58, including liquor retailers. 
General merchandise retailers in major group 56, including department stores and general supermarkets, form a separate category. 
FSS covers meal-oriented restaurants and food services, with drinking houses, beer halls, bars, cabarets, and nightclubs outside its scope. 
Administrative and auxiliary activity rows are omitted, and parent and subordinate categories are counted once. 
The 2012 Census uses the 2007 industry classification, while the 2016 and 2021 Censuses use its 2013 revision. 

\begin{table}[t]
\centering
\begin{threeparttable}
\caption{Broad official industry scope for FRS and meal-oriented FSS}
\label{tab:industry_scope}
\small
\setlength{\tabcolsep}{5pt}
\renewcommand{\arraystretch}{1.08}
\begin{tabularx}{\textwidth}{@{}lY@{\hspace{1.5em}}lY@{}}
\toprule
\multicolumn{2}{c}{Food and beverage retail supply (FRS)} &
\multicolumn{2}{c}{Meal-oriented food-service supply (FSS)} \\
\cmidrule(lr){1-2}\cmidrule(lr){3-4}
Code & Industry category & Code & Industry category \\
\midrule
581 & Grocery stores & 761 & Eating and drinking places, except specialty restaurants \\
582 & Vegetable and fruit stores & 762 & Specialty restaurants \\
583 & Meat and poultry stores & 763 & Soba and udon restaurants \\
584 & Fresh fish stores & 764 & Sushi restaurants \\
585 & Liquor stores & 767 & Coffee shops \\
586 & Confectioneries and bakeries & 769 & Other eating and drinking places \\
589 & Retail food and beverage stores, n.e.c. & 771 & Takeout food services \\
    &                                    & 772 & Food delivery services \\
\bottomrule
\end{tabularx}
\begin{tablenotes}[flushleft]
\footnotesize
\item \textit{Notes.} Drinking houses and beer halls (765), bars, cabarets and nightclubs (766), and administrative or auxiliary activity rows (580, 760, and 770) fall outside the scope. Code 589 incorporates its subordinate recap rows 58A and 58B. Codes 771 and 772 replace their parent row 77.
\end{tablenotes}
\end{threeparttable}
\end{table}

A narrower industry scope, used for robustness checks and the POI validation, uses $\FRS^{\mathrm{narrow}} = \{581, 582, 583, 584, 589\}$ and $\FSS^{\mathrm{narrow}}=\{761, 767, 771, 772\}$.
Suppressed and not-surveyed cells remain missing, while observed zeros remain zero. 

The 2021 Census added corporate-number information to its establishment register. 
Table \ref{tab:cross_wave} reports the pooled 2012--2016 and 2021 estimates separately under their respective Census vintages. 

\subsection{Supply measures, controls, and samples}\label{subsec:capacity_measures}

An Economic Census establishment is a place-based operating unit. 
Persons engaged include proprietors, unpaid family workers, paid directors, and employees attached to the establishment \citep{statisticsBureau2021Terms}. 
For component $s \in \{\FRS, \FSS\}$, municipality $m$, and Census wave $t$, the observed supply measures are
\begin{equation}
\mathbf K^{\mathrm{obs}}_{smt} = \left( N_{smt}, L_{smt}, \frac{L_{smt}}{N_{smt}}, \boldsymbol{\pi}_{smt} \right), 
\label{eq:capacity_vector}
\end{equation}
where $N$ is establishment count, $L$ is total persons engaged, and $\boldsymbol{\pi}$ is establishment-size composition. 
The average number of persons engaged per establishment measures the labor scale corresponding to $\bar{\ell}$ in the framework. 
It measures the number of persons attached to each establishment, distinct from working hours, labor productivity, and the theoretical service quantity $Q$. 
The composition analysis focuses on the share of 1--4-person establishments and the share with at least 20 persons engaged. 
Comparable broad-industry cells are available for 2012 and 2016. 

The baseline includes log population and log total administrative area separately. 
Holding population fixed, a smaller administrative area is described as greater administrative compactness. 
The measure describes administrative compactness, while the spatial validation uses population grids to capture the distribution of residents within municipalities. 
Robustness checks add several local-market controls. 
Component-specific wage controls come from the Basic Survey on Wage Structure \citep{mhlwBasicSurveyWageStructure}.
They use nominal scheduled cash earnings for general workers at the prefecture-by-broad-industry level, with major industry I (wholesale and retail trade) for FRS and major industry M (accommodations, eating and drinking services) for FSS. 
Municipal residential land prices come from the Prefectural Land Price Survey in the National Land Numerical Information system \citep{mlitPrefecturalLandPriceL02}. 
The 2010, 2015, and 2020 survey vintages are mapped to the 2012, 2016, and 2021 Census waves, respectively, using the municipality-level median of residential survey points. 
Robustness checks also use official habitable area, the elderly food-access measure from the Food Accessibility Map produced by PRIMAFF \citep{estatHabitableArea,primaffFoodAccess}, and spatially weighted neighboring-market covariates constructed from the 2020 National Land Numerical Information Administrative Area data \citep{mlitAdministrativeAreaN03}. 

The baseline count and headcount regressions use 5,211 municipality-wave observations for each sector. 
Average-scale regressions require positive establishments and persons engaged, leaving 5,208 FRS and 5,189 FSS observations. 
Table \ref{tab:estimation_samples} summarizes the samples used in the main regressions, cross-sector comparisons, and robustness checks. 

\begin{table}[t]
\centering
\begin{threeparttable}
\caption{Estimation samples under the broad baseline}
\label{tab:estimation_samples}
\small
\setlength{\tabcolsep}{6pt}
\renewcommand{\arraystretch}{1.08}
\begin{tabularx}{\textwidth}{@{}YrrY@{}}
\toprule
Empirical object & FRS & FSS & Inclusion criterion \\
\midrule
\multicolumn{4}{@{}l}{\textit{Panel A. Main sector-specific samples}} \\
$N$ and $L$ & 5,211 & 5,211 & Observed $L$ and $N$ \\
$\log(L/N)$ & 5,208 & 5,189 & Observed $L>0$ and $N>0$ \\
\addlinespace[0.55em]
\multicolumn{4}{@{}l}{\textit{Panel B. Common samples for FRS--FSS comparisons}} \\
$N$ and $L$ & 5,211 & 5,211 & Observed $N$ and $L$ in both FRS and FSS \\
$\log(L/N)$ & 5,189 & 5,189 & Observed $N>0$ and $L>0$ in both FRS and FSS \\
\addlinespace[0.55em]
\multicolumn{4}{@{}l}{\textit{Panel C. Samples requiring additional data}} \\
Establishment-size composition & 3,469 & 3,457 & 2012 and 2016 with observed composition cells \\
Wage and land-price controls, $N$ and $L$ & 5,196 & 5,196 & Baseline sample with nonmissing wage and land-price controls \\
Wage and land-price controls, $\log(L/N)$ & 5,195 & 5,179 & Positive $N,L$ sample with nonmissing wage and land-price controls \\
\bottomrule
\end{tabularx}
\begin{tablenotes}[flushleft]
\footnotesize
\item \textit{Notes.} 
FRS denotes food and beverage retail supply. FSS denotes meal-oriented food-service supply. 
Observation counts refer to municipality-wave observations within each sector. 
The harmonized municipality-wave universe contains 5,223 potential observations (1,741 municipalities $\times$ 3 waves). 
Suppressed, not-surveyed, and otherwise missing Census cells are excluded, while observed zeros are preserved. 
\end{tablenotes}
\end{threeparttable}
\end{table}

\subsection{POI and population-grid validation}\label{subsec:poi_data}

Spatial validation combines the 2021 Economic Census, the 2020 Population Census 500-meter grid \citep{estat2020Mesh}, and Overture Maps Places release 2026-07-22.0 \citep{overture2026Places}. 
Spatial-access measures are constructed from the population grid and POI locations. 
The 2021 Census establishment counts provide a municipality-level cross-source benchmark. 
The analysis includes 466,145 populated grids. 
POI searches use the nationwide stock, so access can cross municipal boundaries. 
Core FRS POIs include convenience stores, grocery stores, butchers, fish retailers, food markets and greengrocers. 
Core FSS POIs include restaurants, cafes, prepared-food services, fast food and food courts. 
The validation pairs these core POI definitions with the narrow Census industry scopes defined above. 
For each populated grid, I measure great-circle nearest-facility distance, the number of facilities within three kilometers, and whether at least one facility lies within one kilometer. 
Municipality outcomes are population-weighted averages across resident grids. 
The three sources refer to 2020, 2021 and July 2026.
The exercise provides cross-sectional spatial validation across these observation dates. 
It measures the correspondence between the Economic Census establishment stock and the later POI stock, together with resident-facing geographic access. 

\section{Empirical Results}\label{sec:empirical}

\subsection{Empirical specification}\label{subsec:empirical_specification}

The regressions examine the observable directions in Proposition \ref{prop:local_organization}. 
They relate establishment counts and average labor scale to administrative area at a given population, then examine spatial access in the separate validation sample. 

Let $X_{mt}$ collect log population, log administrative area, prefecture indicators, and wave indicators. 
For establishment counts and total persons engaged, $Y_{smt} \in \{ N_{smt}, L_{smt} \}$, I estimate 
\begin{equation}
\mathbb{E} \left[Y_{smt} | X_{mt} \right] = \exp \left( \alpha_s + \theta_{P,Y,s}\log P_{mt} + \theta_{A,Y,s}\log A_{mt} + \mu_{p(m),s} + \lambda_{t,s} \right)
\label{eq:ppml_baseline}
\end{equation}
by Poisson pseudo-maximum likelihood (PPML) \citep{santosSilvaTenreyro2006}, where $p(m)$ denotes the prefecture containing municipality $m$, and $\mu_{p(m), s}$ and $\lambda_{t, s}$ denote prefecture and wave fixed effects, respectively. 
For average establishment size, I estimate 
\begin{equation}
\begin{aligned}
\log \left( \frac{L_{smt}}{N_{smt}}\right) = {}&\alpha_s + \theta_{P,\log(L / N), s} \log P_{mt} \\
&+ \theta_{A,\log(L / N),s} \log A_{mt} + \mu_{p(m),s} + \lambda_{t,s} + \varepsilon_{smt}. 
\end{aligned}
\label{eq:ols_baseline}
\end{equation}
by OLS over observations with positive establishments and persons engaged, where $\varepsilon_{smt}$ is the error term. 
I define the compactness gradient as $\kappa_{Y,s} = -\theta_{A,Y,s}$. 
Throughout the results, I report $\kappa_{Y,s}$ rather than the original area coefficient $\theta_{A,Y,s}$. 
For counts, persons engaged, and average persons engaged per establishment, a 1\% reduction in area at fixed population is associated with approximately a $\kappa_{Y,s}\%$ change in the corresponding level. 
Inference is clustered by prefecture. 
Key contrasts are supplemented by restricted wild-cluster score tests with Webb weights \citep{cameronGelbachMiller2008,webb2014,roodmanEtAl2019}. 

\subsection{Extensive and intensive margins}\label{subsec:baseline_results}

Table \ref{tab:baseline_gradients} reports the main conditional gradients for establishment counts, total persons engaged, and average establishment size. 
For FRS, a 1\% reduction in municipal area at fixed population is associated with 0.1425\% fewer establishments. 
The estimate is statistically significant. 
For FSS, the corresponding establishment-count estimate is a smaller and less precisely estimated decline of 0.0382\%. 

\begin{table}[t]
\centering
\begin{threeparttable}
\caption{Baseline conditional gradients for broad FRS and meal-oriented FSS}
\label{tab:baseline_gradients}
\normalsize
\setlength{\tabcolsep}{5pt}
\renewcommand{\arraystretch}{1.10}

\begin{tabular*}{\textwidth}{@{\extracolsep{\fill}}llrrr@{\hspace{1.2em}}rrr@{}}
\toprule
\multicolumn{1}{c}{Outcome}
&
\multicolumn{1}{c}{Estimator}
&
\multicolumn{1}{c}{Population elasticity}
&
\multicolumn{2}{c}{Compactness gradient}
&
\multicolumn{2}{c}{$p$ value}
&
\multicolumn{1}{c}{Obs.}
\\
\cline{3-3} \cline{4-5} \cline{6-7}
&
&
Estimate
&
Estimate
&
SE
&
HC1
&
Wild
&
\\
\midrule

\multicolumn{8}{@{}l}{\textit{Panel A. Food and beverage retail supply (FRS)}} \\
$N$         & PPML & 0.8557 & -0.1425 & 0.0275 & $<0.001$ & 0.0002 & 5,211 \\
$L$         & PPML & 0.9993 & -0.0143 & 0.0172 & 0.408    & 0.4566 & 5,211 \\
$\log(L/N)$ & OLS  & 0.2482 &  0.1488 & 0.0133 & $<0.001$ & 0.0002 & 5,208 \\

\addlinespace[0.55em]

\multicolumn{8}{@{}l}{\textit{Panel B. Meal-oriented food-service supply (FSS)}} \\
$N$         & PPML & 1.0177 & -0.0382 & 0.0507 & 0.454    & 0.5734 & 5,211 \\
$L$         & PPML & 1.1517 &  0.0905 & 0.0521 & 0.089    & 0.0352 & 5,211 \\
$\log(L/N)$ & OLS  & 0.2220 &  0.1208 & 0.0091 & $<0.001$ & 0.0002 & 5,189 \\
\bottomrule
\end{tabular*}

\begin{tablenotes}[flushleft]
\footnotesize
\item \textit{Notes.}
The OLS rows use $\log(L / N)$ as the outcome. 
The population elasticity holds total administrative area fixed. 
The compactness gradient is the negative coefficient on log total administrative area at fixed population.
HC1 standard errors are clustered by prefecture, with 46 reference degrees of freedom. 
Wild $p$ values are from the restricted wild-cluster score bootstrap. 
\end{tablenotes}
\end{threeparttable}
\end{table}

\begin{figure}[t]
    \begin{minipage}[b]{\textwidth}
        \centering
        \includegraphics[width=\linewidth]{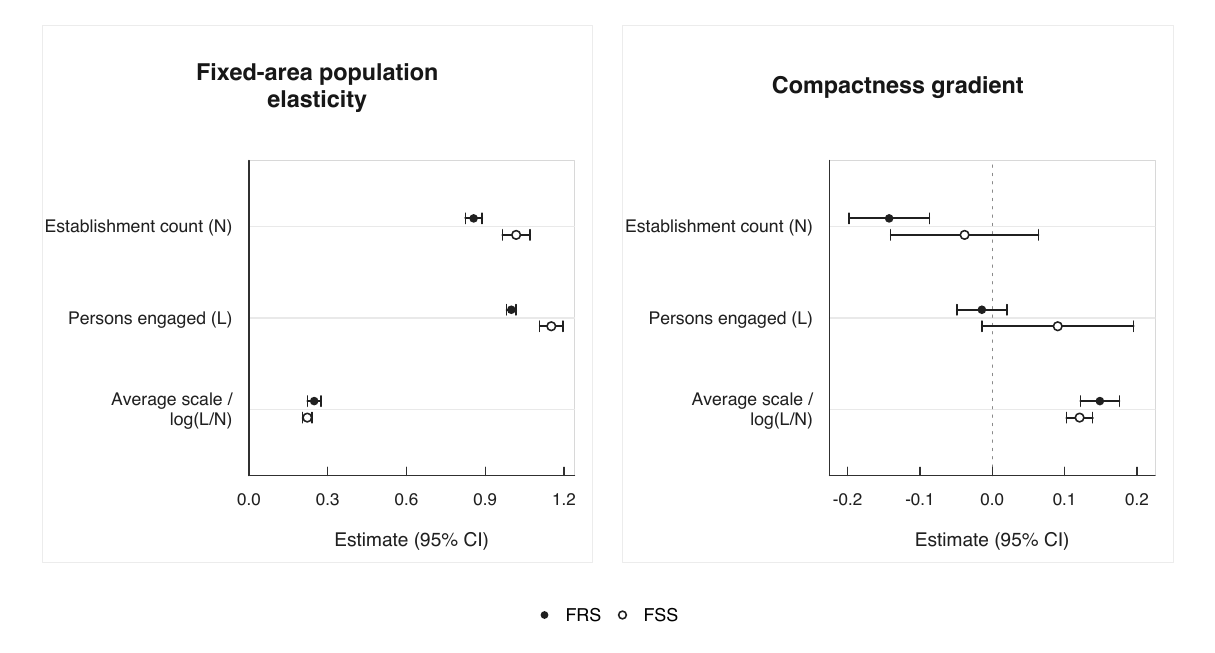}
        \captionsetup{width=.95\textwidth, font=footnotesize}
        \captionof{figure}{
        Fixed-area population elasticity ($\theta_{P, Y, s}$) and compactness gradient ($\kappa_{Y,s} = - \theta_{A, Y, s}$) across establishment and labor measures. 
        Points report the estimates in Table \ref{tab:baseline_gradients}. Bars show prefecture-clustered 95 percent confidence intervals. 
        The administrative-compactness gradient is the negative of the log-area coefficient at fixed population. 
        }
        \label{fig:main_capacity_gradients}
    \end{minipage}
\end{figure}

Average establishment size moves in the opposite direction. 
A 1\% reduction in area is associated with 0.1488\% more persons engaged per establishment in FRS and 0.1208\% more in FSS. 
Both estimates are statistically significant. 
The total-headcount estimates have smaller absolute magnitudes than the average-scale estimates. 
For FRS, a 1\% reduction in area is associated with 0.0143\% fewer persons engaged, with a confidence interval spanning zero. 
For FSS, it is associated with 0.0905\% more persons engaged, and its statistical significance depends on the inference method. 
Figure \ref{fig:main_capacity_gradients} visualizes the same three margins and makes the opposing count and average-scale gradients directly comparable. 

The FRS count and average-scale estimates support the opposing directions in Proposition \ref{prop:local_organization}. 
For FSS, a positive average-scale gradient accompanies a less precisely estimated negative establishment-count gradient. 
The different count and headcount gradients establish that establishment numbers and labor input represent distinct margins of local supply. 

On positive cells, the accounting identity is
\begin{equation}
\log L_{smt} = \log N_{smt} + \log \! \left( \frac{L_{smt}}{N_{smt}} \right). 
\label{eq:accounting_identity}
\end{equation}
Estimating all three log outcomes on the same sample yields the exact decomposition in Table \ref{tab:decomposition}.

\begin{table}[t]
\centering
\begin{threeparttable}
\caption{Accounting-consistent log-log decomposition on sector-specific positive samples}
\label{tab:decomposition}
\setlength{\tabcolsep}{6pt}
\renewcommand{\arraystretch}{1.08}
\begin{tabular*}{0.90\textwidth}{@{\extracolsep{\fill}}lrrrrr@{}}
\toprule
Component & \multicolumn{3}{c}{Compactness gradient} & Offset share & \shortstack{Reconstructed\\$\kappa_{\log L}$} \\
\cmidrule(lr){2-4}
 & $\kappa_{\log L}$ & $\kappa_{\log N}$ & $\kappa_{\log(L/N)}$ & & \\
\midrule
FRS & -0.0253 & -0.1741 & 0.1488 & 85.5\% & -0.0253 \\
FSS & 0.0102 & -0.1106 & 0.1208 & 109.2\% & 0.0102 \\
\bottomrule
\end{tabular*}
\begin{tablenotes}[flushleft]
\footnotesize
\item \textit{Notes.} All three equations are estimated on the same strictly positive observations with identical right-hand-side variables. The offset share is the positive scale gradient divided by the absolute value of the negative establishment-count gradient.
\end{tablenotes}
\end{threeparttable}
\end{table}

Within each sector, I estimate $\log L$, $\log N$, and $\log(L / N)$ by OLS using the same positive observations, population and area controls, and prefecture and wave fixed effects. 
The identity $\log L = \log N + \log(L / N)$ holds for every observation. 
Since OLS is linear in the dependent variable, applying the same regression to these three outcomes gives 
\begin{equation}
\widehat{\kappa}_{\log L, s} = \widehat{\kappa}_{\log N, s} + \widehat{\kappa}_{\log(L / N),s}. 
\label{eq:estimated_accounting_decomposition}
\end{equation}
This equality is exact before rounding. 
Thus, Table \ref{tab:decomposition} separates the total-headcount gradient into establishment-count and average-scale components. 
Its count and headcount estimates differ from
Table \ref{tab:baseline_gradients}, which uses PPML rather than OLS and retains observed zeros. 

For FRS, a 1\% reduction in municipal area at fixed population is associated with 0.1741\% fewer establishments but 0.1488\% more persons engaged per establishment. 
These two changes largely offset each other, leaving total persons engaged 0.0253\% lower. 
Thus, the positive average-scale gradient offsets 85.5\% of the negative establishment-count gradient. 

For FSS, a 1\% reduction in area is associated with 0.1106\% fewer establishments and 0.1208\% more persons engaged per establishment. 
Total persons engaged is consequently 0.0102\% higher. 
The positive average-scale gradient offsets 109.2\% of the negative establishment-count gradient. 

On these sector-specific positive samples, smaller areas are associated with fewer but larger establishments and much smaller differences in total labor. 
This is consistent with the ambiguous total-labor response in Equation \eqref{eq:theory_total_labor}. 

The baseline estimates pool the 2012, 2016, and 2021 waves. 
Table \ref{tab:cross_wave} splits the sample into pooled 2012--2016 data and the 2021 cross-section. 
The FRS estimates change only a little across the two samples, while the FSS count gradient shows more variation. 
In both components, the count point estimate remains negative and the average-scale point estimate remains positive. 

\begin{table}[t]
\centering
\begin{threeparttable}
\caption{Administrative-compactness gradients in pooled 2012--2016 and 2021 samples}
\label{tab:cross_wave}
\small
\renewcommand{\arraystretch}{1.08}
\begin{tabular*}{0.72\textwidth}{@{\extracolsep{\fill}}lrr@{}}
\toprule
Outcome & Pooled 2012--2016 & 2021 only \\
\midrule
\multicolumn{3}{@{}l}{\textit{Panel A. Food and beverage retail supply (FRS)}} \\
$N$ & -0.1401 & -0.1477 \\
$L$ & -0.0146 & -0.0136 \\
$\log(L/N)$ & 0.1431 & 0.1596 \\
\addlinespace[0.4em]
\multicolumn{3}{@{}l}{\textit{Panel B. Meal-oriented food-service supply (FSS)}} \\
$N$ & -0.0285 & -0.0582 \\
$L$ & 0.0961 & 0.0801 \\
$\log(L/N)$ & 0.1163 & 0.1292 \\
\bottomrule
\end{tabular*}
\begin{tablenotes}[flushleft]
\footnotesize
\item \textit{Notes.} 
The table reports fixed-population administrative-compactness gradients. 
\end{tablenotes}
\end{threeparttable}
\end{table}

\begin{figure}[t]
    \begin{minipage}[b]{\textwidth}
        \centering
        \includegraphics[width=\linewidth]{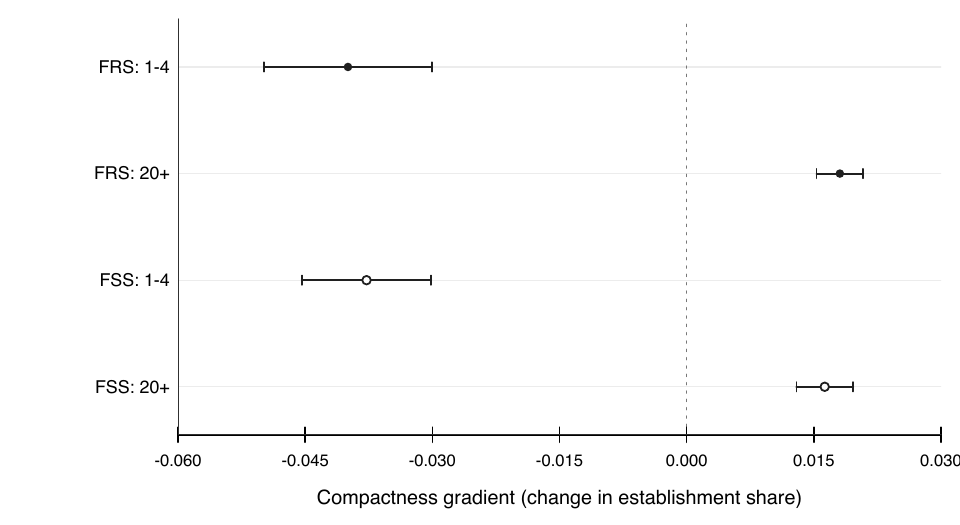}
        \captionsetup{width=.95\textwidth, font=footnotesize}
        \captionof{figure}{
        Establishment-size composition across municipal administrative-compactness gradients. 
        The figure uses the broad official industry scope and the comparable 2012--2016 composition sample. 
        Points report the estimates in Table \ref{tab:size_composition}. 
        Bars show prefecture-clustered 95 percent confidence intervals. 
        }
        \label{fig:size_composition}
    \end{minipage}
\end{figure}

Table \ref{tab:size_composition} provides a complementary size-composition check. 
At fixed population, municipalities with smaller administrative areas have lower 1--4-person establishment shares and higher 20-plus shares in both components. 
A 1\% reduction in area is associated with about a 0.038--0.040 percentage-point decline in the 1--4-person share and a 0.016--0.018 percentage-point increase in the 20-plus share. 
Figure \ref{fig:size_composition} displays the corresponding estimates and confidence intervals. 
These results show that the average-scale differences are accompanied by differences in the establishment-size distribution. 

\begin{table}[t]
\centering
\begin{threeparttable}
\caption{Establishment-size composition and municipal administrative area, 2012--2016}
\label{tab:size_composition}
\small
\renewcommand{\arraystretch}{1.08}
\begin{tabular*}{0.80\textwidth}{@{\extracolsep{\fill}}llrr@{}}
\toprule
Component & Establishment share & Compactness gradient & Obs. \\
\midrule
FRS & 1--4 persons engaged & -0.0400 & 3,469 \\
FRS & 20 or more persons engaged & 0.0181 & 3,469 \\
\addlinespace[0.25em]
FSS & 1--4 persons engaged & -0.0378 & 3,457 \\
FSS & 20 or more persons engaged & 0.0163 & 3,457 \\
\bottomrule
\end{tabular*}
\begin{tablenotes}[flushleft]
\footnotesize
\item \textit{Notes.} 
The broad-industry composition analysis uses the comparable 2012 and 2016 cells, while the 2021 wave is outside the composition series. Outcomes are shares, so coefficients are changes in shares associated with a one-unit increase in the negative log administrative-area measure at fixed population. 
\end{tablenotes}
\end{threeparttable}
\end{table}

Table \ref{tab:sector_differences} compares the FRS and FSS gradients. 
For each outcome, both sectors use the same municipality-wave observations. 
The confidence intervals account for within-prefecture correlation between the sector estimates. 
Relative to FRS, FSS has more positive establishment-count and total-headcount gradients but a smaller average-scale gradient. 
All three differences are statistically significant at the 5 percent level. 

\begin{table}[t]
\centering
\begin{threeparttable}
\caption{Common-sample differences in compactness gradients between FSS and FRS}
\label{tab:sector_differences}
\small
\setlength{\tabcolsep}{5pt}
\renewcommand{\arraystretch}{1.08}
\begin{tabular*}{0.94\textwidth}{@{\extracolsep{\fill}}llrcr@{}}
\toprule
Outcome & Estimator & Difference & 95\% confidence interval
& \shortstack{Obs.} \\
\midrule
$N$ & PPML & 0.1043 & $[0.0529,\,0.1557]$ & 5,211 \\
$L$ & PPML & 0.1049 & $[0.0318,\,0.1780]$ & 5,211 \\
$\log(L/N)$ & OLS & -0.0291 & $[-0.0528,\,-0.0054]$ & 5,189 \\
\bottomrule
\end{tabular*}
\begin{tablenotes}[flushleft]
\footnotesize
\item \textit{Notes.}
Differences are $\Delta\kappa_Y=\kappa_{Y,\FSS}-\kappa_{Y,\FRS}$. 
For each outcome, the two sectors use identical municipality-wave observations. 
All equations include log population, log administrative area, and sector-specific prefecture and wave fixed effects. 
Confidence intervals use the joint prefecture-clustered HC1 covariance matrix with 46 reference degrees of freedom. 
\end{tablenotes}
\end{threeparttable}
\end{table}

\subsection{Spatial access}\label{subsec:poi_results}

Let $\mathcal G_m$ denote the set of populated 500-meter grids in municipality $m$, 
$w_{mg}$ grid $g$'s share of municipal population, $x_g$ its centroid, and $z_{js}$ the location of facility $j$ in component $s$. 
The main access measures are population-weighted nearest-facility distance, 
\begin{equation}
D_{ms} = \sum_{g \in \mathcal{G}_m} w_{mg} \min_j d(x_g, z_{js}), 
\label{eq:access_mean_distance}
\end{equation}
nearby choice-set size, 
\begin{equation}
V_{ms}(r) = \sum_{g \in \mathcal{G}_m} w_{mg} \left[ \sum_j \mathbf{1} \! \left\{ d(x_g, z_{js}) \leq r \right\} \right], 
\label{eq:access_choice_set}
\end{equation}
and short-radius coverage, 
\begin{equation}
G_{ms}(r) = \sum_{g \in \mathcal{G}_m} w_{mg} \mathbf 1 \! \left\{ \min_j d(x_g, z_{js}) \leq r \right\}. 
\label{eq:access_coverage}
\end{equation}
Thus, $V_{ms}(r)$ is the population-weighted expected number of facilities within radius $r$, whereas $G_{ms}(r)$ is the population share with at least one facility within that radius. 
The former measures nearby choice-set size and can exceed one, while the latter measures coverage and is bounded between zero and one. 
Mean nearest distance is the spatial outcome in Proposition \ref{prop:local_organization}. 
Choice sets and coverage provide supplementary descriptions of access. 
The validation first checks cross-source correspondence and then relates access outcomes to Census establishment counts while controlling for average labor scale, population, administrative area, and prefecture fixed effects. 
In the main validation results, I report $\log D_{ms}$, $\log[1 + V_{ms}(3\text{ km})]$, and $G_{ms}(1\text{ km})$. 

\begin{figure}[t]
    \begin{minipage}[b]{\textwidth}
        \centering
        \includegraphics[width=\linewidth]{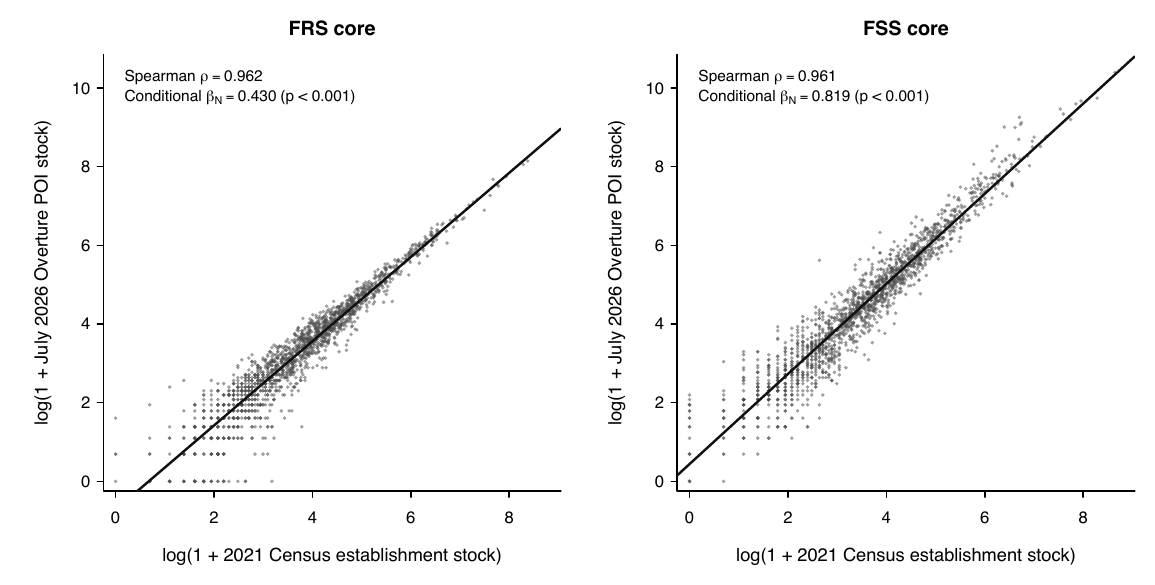}
        \captionsetup{width=.95\textwidth, font=footnotesize}
        \captionof{figure}{
        Cross-source correspondence between Economic Census establishments under the narrow industry scope and core Overture POI stock. 
        Economic Census establishments are dated 2021 and POIs come from Overture Maps Places release 2026-07-22.0. 
        Lines show raw bivariate OLS fits. 
        The annotated $\beta_N$ additionally controls for log population, log administrative area, and prefecture fixed effects. 
        The figure provides cross-sectional cross-source validation using the two observation years. 
        }
        \label{fig:poi_validation}
    \end{minipage}
\end{figure}

Figure \ref{fig:poi_validation} compares 2021 Economic Census establishment counts under the narrow industry scope with the corresponding July 2026 Overture POI stock. 
The fitted lines show raw bivariate OLS associations, while the reported conditional coefficients additionally control for log population, log administrative area, and prefecture fixed effects. 
The raw rank correspondence is strong, with Spearman correlations of 0.962 for FRS and 0.961 for FSS. 
The association remains positive after controlling for log population, log administrative area, and prefecture fixed effects. 
Thus, the independent POI data closely track the cross-sectional establishment variation measured in the Economic Census. 

Table \ref{tab:poi_validation} reports three complementary pieces of regression evidence. 
Panel A reports cross-source correspondence between Census establishments and POI stocks. 
Panel B asks whether municipalities with more Census establishments have better resident-facing spatial access after controlling for average labor scale, population, administrative area, and prefecture fixed effects. 
Panel C compares how establishment counts and spatial-access outcomes vary with municipal area at fixed population. 

\begin{table}[t]
\centering
\begin{threeparttable}
\caption{POI--population-grid spatial validation using core POIs and Census establishments under the narrow industry scope}
\label{tab:poi_validation}
\small
\setlength{\tabcolsep}{7pt}
\renewcommand{\arraystretch}{1.02}
\begin{tabular*}{0.92\textwidth}{@{\extracolsep{\fill}}lrr@{}}
\toprule
Statistic or outcome & FRS & FSS \\
\midrule
\multicolumn{3}{@{}l}{\textit{Panel A. Cross-source correspondence}} \\
Raw Census establishments--POI stock Spearman correlation & 0.962 & 0.961 \\
Conditional coefficient on $\log(1 + N)$ & 0.4299 & 0.8186 \\
 & (0.0539) & (0.0556) \\
\addlinespace[0.45em]
\multicolumn{3}{@{}l}{\textit{Panel B. Establishment margin and resident-facing access}} \\
Log mean nearest distance, $\log D_{ms}$ & -0.1083 & -0.3378 \\
 & (0.0327) & (0.0303) \\
Nearby choice-set size, $\log[1 + V_{ms}(3\text{ km})]$ & 0.1581 & 0.5675 \\
 & (0.0689) & (0.0778) \\
One-kilometer population coverage, $G_{ms}(1\text{ km})$ & 0.0344 & 0.0664 \\
 & (0.0150) & (0.0128) \\
\addlinespace[0.45em]
\multicolumn{3}{@{}l}{\textit{Panel C. Direct fixed-population administrative-compactness gradient}} \\
Census establishment count (2021, narrow scope) & -0.1439 & -0.1069 \\
\addlinespace[0.25em]
Log mean nearest distance, $\log D_{ms}$ & -0.3509 & -0.2657 \\
 & (0.0124) & (0.0117) \\
Nearby choice-set size, $\log[1 + V_{ms}(3\text{ km})]$ & 0.4001 & 0.3893 \\
 & (0.0253) & (0.0320) \\
One-kilometer population coverage, $G_{ms}(1\text{ km})$ & 0.0872 & 0.0571 \\
 & (0.0078) & (0.0059) \\
\bottomrule
\end{tabular*}
\begin{tablenotes}[flushleft]
\footnotesize
\item \textit{Notes.} Parentheses contain prefecture-clustered HC1 standard errors. 
In Panel A, the conditional coefficient is from a regression of $\log(1 + \mathrm{POI\ stock})$ on $\log(1 + N)$, log population, log administrative area, and prefecture fixed effects. 
Panel B reports the coefficient on $\log(1 + N)$ in regressions that additionally control for $\log(L / N)$. 
Panel C reports fixed-population compactness gradients.
The Census-count row gives the 2021 narrow-scope point estimates. 
For spatial-access outcomes, the estimates are the negative log-area coefficients from OLS regressions on log population, log administrative area, and prefecture fixed effects. 
\end{tablenotes}
\end{threeparttable}
\end{table}

Panel B of Table \ref{tab:poi_validation} compares municipalities at a given population and administrative area, additionally controlling for average establishment size and prefecture fixed effects. 
More Census establishments are associated with shorter nearest-facility distances, larger three-kilometer choice sets, and higher one-kilometer coverage. 

Panel C instead compares municipalities with different areas at a given population. 
In the 2021 narrow-scope validation sample, the establishment-count gradients are $-0.1439$ for FRS and $-0.1069$ for FSS. 
The corresponding nearest-distance gradients are $-0.3509$ and $-0.2657$. 
Smaller administrative areas are therefore associated with fewer establishments but shorter resident-to-facility distances, consistent with the sign pattern in Proposition \ref{prop:local_organization}. 
Larger nearby choice sets and higher short-radius coverage provide complementary evidence of better spatial access.
The joint pattern shows how fewer establishments can coexist with shorter resident-to-facility distances and broader local access across municipalities with different spatial conditions. 

\begin{figure}[t]
    \begin{minipage}[b]{\textwidth}
        \centering
        \includegraphics[width=\linewidth]{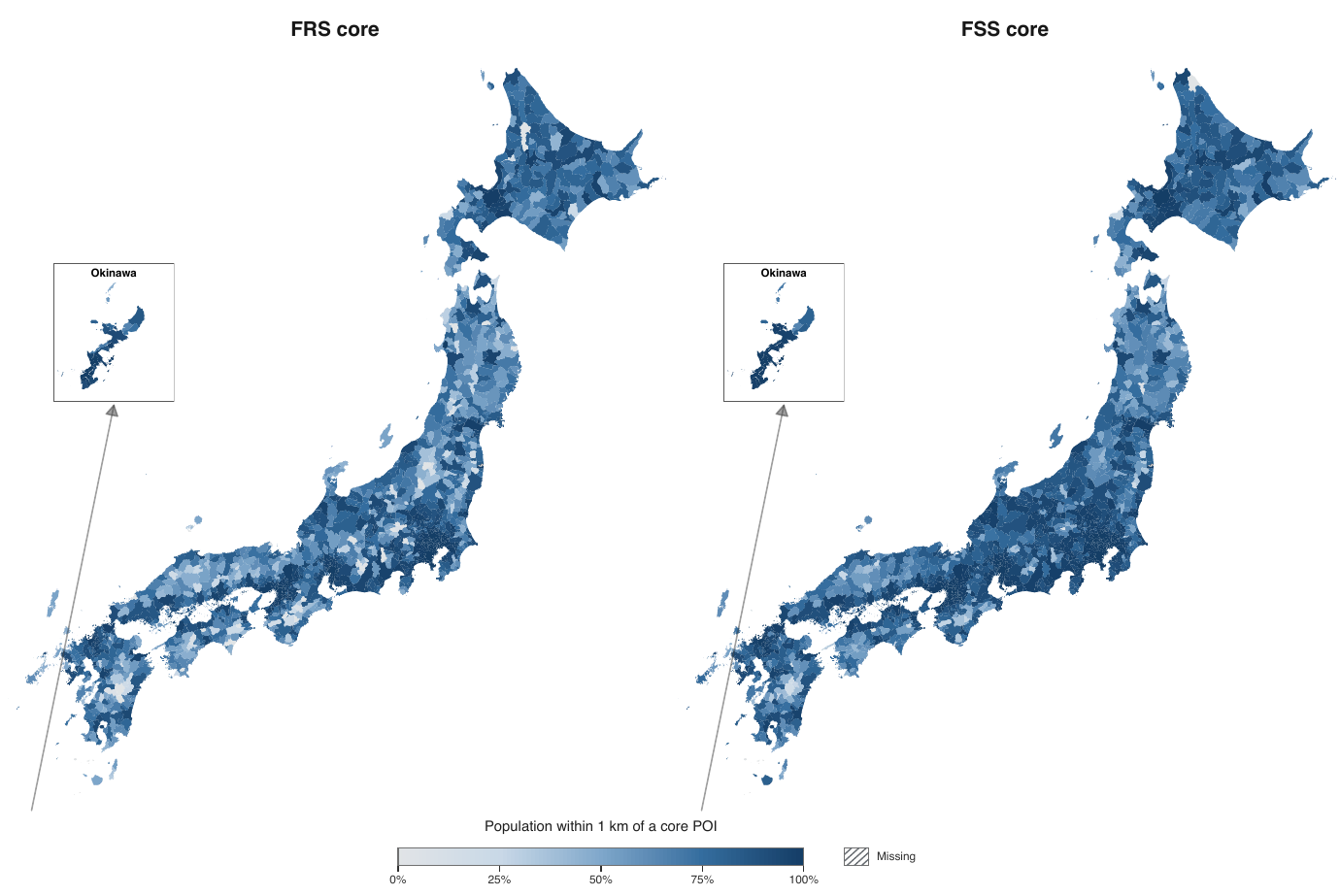}
        \captionsetup{width=.96\textwidth, font=footnotesize}
        \captionof{figure}{
        Nationwide population-weighted access within one kilometer of core food-sector POIs. 
        The left panel reports food and beverage retail supply (FRS) and the right panel reports meal-oriented food-service supply (FSS). 
        Municipality shading is $G_{ms}(1\text{ km})$ from Equation \eqref{eq:access_coverage} and measures the share of the 2020 municipal population residing in populated 500-meter grids whose centroids lie within one kilometer of at least one core Overture Maps POI from release 2026-07-22.0.
        Darker shading indicates higher coverage, while diagonal hatching marks missing values. 
        Facility searches are nationwide, so facilities across municipal borders are included. 
        Okinawa is shown as an inset, and the outlying Tokyo islands are omitted from the display. 
        The statistic measures the share of residents with a nearby food-sector facility. 
        }
        \label{fig:national_food_access_coverage}
    \end{minipage}
\end{figure}

Figure \ref{fig:national_food_access_coverage} maps the one-kilometer coverage outcome in Panel C of Table \ref{tab:poi_validation}.
For each municipality and component, the mapped value is the share of the 2020 population assigned to populated 500-meter grids whose centroids lie within one kilometer of at least one core POI.
Because facilities are searched nationwide, a POI located across a municipal boundary contributes to access when it falls within the distance threshold.

The maps reveal substantial within-prefecture heterogeneity. 
High coverage can occur even in territorially large municipalities when residents are concentrated near service points, whereas low values identify municipalities in which a larger population share remains beyond the one-kilometer threshold. 
The FSS panel is darker in many municipalities than the FRS panel, indicating broader short-radius coverage for the core meal-oriented POI set. 

\subsection{Robustness}\label{subsec:robustness}

Table \ref{tab:robustness_summary} summarizes the robustness checks that are most directly comparable to the baseline count--scale result.
The table focuses on establishment counts and average establishment size, because these are the two margins whose opposing signs define the central empirical pattern.

\begin{table}[t]
\centering
\begin{threeparttable}
\caption{Robustness of the count--scale pattern}
\label{tab:robustness_summary}
\small
\setlength{\tabcolsep}{5pt}
\renewcommand{\arraystretch}{1.08}
\begin{tabular*}{\textwidth}{@{\extracolsep{\fill}}lrrrr@{}}
\toprule
Specification & $\kappa_{N,\FRS}$ & $\kappa_{\log(L/N),\FRS}$ & $\kappa_{N,\FSS}$ & $\kappa_{\log(L/N),\FSS}$ \\
\midrule
Broad baseline & -0.1425 & 0.1488 & -0.0382 & 0.1208 \\
Narrow industry scope & -0.1381 & 0.1562 & -0.0894 & 0.1058 \\
Wage and residential land-price controls & -0.1988 & 0.1235 & -0.2300 & 0.0846 \\
Habitable-area measure & -0.1560 & 0.1391 & -0.0237 & 0.1442 \\
\bottomrule
\end{tabular*}
\begin{tablenotes}[flushleft]
\footnotesize
\item \textit{Notes.}
The broad baseline uses total administrative area.
The narrow row uses the narrow industry definitions.
The wage-and-land row adds component-specific prefecture-by-wave broad-industry wages and municipal residential land prices on complete-case samples.
The habitable-area row replaces total administrative area with official habitable area.
\end{tablenotes}
\end{threeparttable}
\end{table}

The count and average-scale estimates preserve their opposing signs across these specifications. 
The narrow definition changes magnitudes, especially for the FSS count gradient, but preserves $\kappa_N < 0$ and $\kappa_{\log(L / N)} > 0$ in both components. 
Adding wage and residential land-price controls makes the count gradients more negative while leaving average-scale gradients positive. 
Replacing total administrative area with habitable area also preserves the sign pair. 
Table \ref{tab:cross_wave} shows the same directions in the pooled 2012–2016 sample and the 2021 cross-section. 

Leave-one-industry-out checks confirm the direction of the count and average-scale gradients across individual industry exclusions. 
All 15 leave-one-industry-out specifications preserve a negative establishment-count point estimate and a positive average-scale estimate. 
A non-food retail benchmark also has a negative count gradient of $-0.1062$, placing the food-sector pattern within broader local retail organization. 

Quadratic specifications place the fitted turning points at the upper tail or beyond the observed support. 
The implied turning point lies near the 99.94th percentile for FRS establishment counts and the 94.57th percentile for FRS average scale, while the other turning points lie outside the observed support. 

Spatial checks also add weighted averages of neighboring municipalities' population, density, wages, and land prices, using either shared-boundary neighbors or five nearest neighbors weighted by inverse distance.
Both neighbor structures are constructed from the 2020 National Land Numerical Information Administrative Area polygons \citep{mlitAdministrativeAreaN03}.
Count results vary more across the two neighbor definitions, whereas the local average-scale gradients preserve their signs more consistently.
The added neighboring covariates reduce mean residual Moran's $I$ from 0.1860 to 0.1732 under shared-boundary weights and from 0.1888 to 0.1807 under five-nearest-neighbor weights.
The remaining positive residual Moran's $I$ values indicate persistent spatial dependence, and the estimates are interpreted as conditional associations.

\section{Conclusion}\label{sec:conclusion}

Local food services can be organized through different combinations of establishment numbers, labor scale, and geographic coverage. 
A simple partial-equilibrium benchmark organizes this pattern through the trade-off between fixed operating costs and residents' travel costs. 
Under the stated demand condition, a smaller spatial extent at fixed population can support fewer but larger establishments while shortening resident-to-facility distances. 
The economic implication is that fewer service points can coexist with a relatively stable labor input and improved spatial proximity. 

The Japanese municipality evidence documents the corresponding patterns in local establishment organization and spatial access. 
Smaller administrative areas are associated with fewer FRS establishments and larger average labor scale in both FRS and FSS. 
The broad FSS count estimate remains imprecise. 
In the common-sample log decomposition, the average-scale gradient offsets most or all of the negative count gradient, leaving total labor nearly unchanged. 
In the matched spatial validation, negative count gradients coexist with shorter nearest distances, larger nearby choice sets, and higher short-radius coverage. 

Future research could quantify the operating-cost--travel-cost trade-off by combining establishment-level output, operating costs, and employment with household shopping and travel data. 
Such evidence would help assess the joint changes in operating costs and residents' travel costs when establishment numbers decline. 
Tracking openings, closures, and relocations would also clarify how changes in the establishment network reshape household access and local employment. 

\section*{Declaration on the Use of AI Tools}

OpenAI's ChatGPT and Codex were used as supporting tools during the preparation and verification of this manuscript in 2026. 
Their assistance comprised four tasks. 
First, they reviewed grammar, typographical errors, readability, and the accuracy of written expression. 
Second, under the research design and instructions established by the author, they assisted in retrieving publicly available official data and checking data provenance, definitions, completeness, and consistency. 
Third, they helped compare the empirical results, tables, figures, and corresponding manuscript descriptions with the analysis outputs and code to identify possible discrepancies. 
Fourth, under the author's specific instructions, they assisted in adjusting figure layouts, font sizes, and visual presentation. 
The author reviewed and validated all analytical code, including code developed or revised with AI assistance, and verified the data processing, empirical results, figures, and manuscript text. 

All research questions, theoretical and empirical decisions, interpretations, and final revisions remained under the author's control. 
The author takes full responsibility for the accuracy, integrity, and reproducibility of the data processing, code, empirical results, figures, and submitted manuscript. 

\clearpage
\bibliographystyle{plainnat}
\bibliography{references}

@article{berryWaldfogel2010,
  author  = {Berry, Steven T. and Waldfogel, Joel},
  title   = {Product Quality and Market Size},
  journal = {The Journal of Industrial Economics},
  year    = {2010},
  volume  = {58},
  number  = {1},
  pages   = {1--31},
  doi     = {10.1111/j.1467-6451.2010.00404.x}
}

@article{bresnahanReiss1991,
  author  = {Bresnahan, Timothy F. and Reiss, Peter C.},
  title   = {Entry and Competition in Concentrated Markets},
  journal = {Journal of Political Economy},
  year    = {1991},
  volume  = {99},
  number  = {5},
  pages   = {977--1009},
  doi     = {10.1086/261786}
}

@article{cameronGelbachMiller2008,
  author  = {Cameron, A. Colin and Gelbach, Jonah B. and Miller, Douglas L.},
  title   = {Bootstrap-Based Improvements for Inference with Clustered Errors},
  journal = {The Review of Economics and Statistics},
  year    = {2008},
  volume  = {90},
  number  = {3},
  pages   = {414--427},
  doi     = {10.1162/rest.90.3.414}
}

@article{campbellHopenhayn2005,
  author  = {Campbell, Jeffrey R. and Hopenhayn, Hugo A.},
  title   = {Market Size Matters},
  journal = {The Journal of Industrial Economics},
  year    = {2005},
  volume  = {53},
  number  = {1},
  pages   = {1--25},
  doi     = {10.1111/j.0022-1821.2005.00243.x}
}

@article{coutureHandbury2020,
  author  = {Couture, Victor and Handbury, Jessie},
  title   = {{Urban Revival in America}},
  journal = {Journal of Urban Economics},
  year    = {2020},
  volume  = {119},
  pages   = {103267},
  doi     = {10.1016/j.jue.2020.103267}
}

@article{ellickson2007,
  author  = {Ellickson, Paul B.},
  title   = {{Does Sutton Apply to Supermarkets?}},
  journal = {The RAND Journal of Economics},
  year    = {2007},
  volume  = {38},
  number  = {1},
  pages   = {43--59},
  doi     = {10.1111/j.1756-2171.2007.tb00043.x}
}

@article{ellickson2013,
  author  = {Ellickson, Paul B.},
  title   = {Supermarkets as a Natural Oligopoly},
  journal = {Economic Inquiry},
  year    = {2013},
  volume  = {51},
  number  = {2},
  pages   = {1142--1154},
  doi     = {10.1111/j.1465-7295.2011.00432.x}
}

@article{glaeserKolkoSaiz2001,
  author  = {Glaeser, Edward L. and Kolko, Jed and Saiz, Albert},
  title   = {Consumer City},
  journal = {Journal of Economic Geography},
  year    = {2001},
  volume  = {1},
  number  = {1},
  pages   = {27--50},
  doi     = {10.1093/jeg/1.1.27}
}

@article{holmes2011,
  author  = {Holmes, Thomas J.},
  title   = {The Diffusion of {Wal-Mart} and Economies of Density},
  journal = {Econometrica},
  year    = {2011},
  volume  = {79},
  number  = {1},
  pages   = {253--302},
  doi     = {10.3982/ECTA7699}
}

@article{jia2008,
  author  = {Jia, Panle},
  title   = {What Happens When {Wal-Mart} Comes to Town: An Empirical Analysis of the Discount Retailing Industry},
  journal = {Econometrica},
  year    = {2008},
  volume  = {76},
  number  = {6},
  pages   = {1263--1316},
  doi     = {10.3982/ECTA6649}
}

@techreport{kondoOkubo2020Selection,
  author      = {Kondo, Keisuke and Okubo, Toshihiro},
  title       = {The Impact of Market Size on Firm Selection},
  institution = {Research Institute of Economy, Trade and Industry},
  type        = {RIETI Discussion Paper},
  number      = {20-E-053},
  year        = {2020},
  note        = {First draft April 2020; revised August 2025},
  url         = {https://www.rieti.go.jp/en/publications/summary/20050016.html}
}

@article{matsa2011,
  author  = {Matsa, David A.},
  title   = {Competition and Product Quality in the Supermarket Industry},
  journal = {The Quarterly Journal of Economics},
  year    = {2011},
  volume  = {126},
  number  = {3},
  pages   = {1539--1591},
  doi     = {10.1093/qje/qjr031}
}

@article{mazzolariRagusa2013,
  author  = {Mazzolari, Francesca and Ragusa, Giuseppe},
  title   = {Spillovers from High-Skill Consumption to Low-Skill Labor Markets},
  journal = {The Review of Economics and Statistics},
  year    = {2013},
  volume  = {95},
  number  = {1},
  pages   = {74--86},
  doi     = {10.1162/REST_a_00234}
}

@article{morikawa2011,
  author  = {Morikawa, Masayuki},
  title   = {Economies of Density and Productivity in Service Industries: An Analysis of Personal-Service Industries Based on Establishment-Level Data},
  journal = {The Review of Economics and Statistics},
  year    = {2011},
  volume  = {93},
  number  = {1},
  pages   = {179--192},
  doi     = {10.1162/REST_a_00065}
}

@techreport{morikawa2017,
  author      = {Morikawa, Masayuki},
  title       = {One Hundred Years of Service Industries and Policy: An Overview},
  institution = {Research Institute of Economy, Trade and Industry},
  type        = {RIETI Policy Discussion Paper},
  number      = {17-P-003},
  year        = {2017},
  note        = {In Japanese},
  url         = {https://www.rieti.go.jp/jp/publications/summary/17020018.html}
}

@misc{overture2026Places,
  author       = {{Overture Maps Foundation}},
  title        = {{Overture Maps Places, Release 2026-07-22.0}},
  year         = {2026},
  howpublished = {Data release, theme=places, type=place},
  url          = {https://docs.overturemaps.org/release-calendar/},
  note         = {Accessed 30 July 2026}
}

@article{roodmanEtAl2019,
  author  = {Roodman, David and Nielsen, Morten {\O}rregaard and MacKinnon, James G. and Webb, Matthew D.},
  title   = {Fast and Wild: Bootstrap Inference in {Stata} Using boottest},
  journal = {The Stata Journal},
  year    = {2019},
  volume  = {19},
  number  = {1},
  pages   = {4--60},
  doi     = {10.1177/1536867X19830877}
}

@article{santosSilvaTenreyro2006,
  author  = {Santos Silva, J. M. C. and Tenreyro, Silvana},
  title   = {The Log of Gravity},
  journal = {The Review of Economics and Statistics},
  year    = {2006},
  volume  = {88},
  number  = {4},
  pages   = {641--658},
  doi     = {10.1162/rest.88.4.641}
}

@techreport{webb2014,
  author      = {Webb, Matthew D.},
  title       = {Reworking Wild Bootstrap Based Inference for Clustered Errors},
  institution = {Queen's University, Department of Economics},
  type        = {Queen's Economics Department Working Paper},
  number      = {1315},
  year        = {2014},
  url         = {https://www.econ.queensu.ca/research/working-papers/1315}
}

@techreport{verPloegEtAl2009,
  author      = {Ver Ploeg, Michele and Breneman, Vince and Farrigan, Tracey and Hamrick, Karen and Hopkins, David and Kaufman, Phillip and Lin, Biing-Hwan and Nord, Mark and Smith, Travis and Williams, Ryan and Kinnison, Kelly and Olander, Carol and Singh, Anita and Tuckermanty, Elizabeth},
  title       = {Access to Affordable and Nutritious Food: Measuring and Understanding Food Deserts and Their Consequences},
  institution = {U.S. Department of Agriculture, Economic Research Service},
  type        = {Administrative Publication},
  number      = {AP-036},
  year        = {2009},
  url         = {https://www.ers.usda.gov/publications/pub-details/?pubid=42729}
}

@misc{primaffFoodAccess,
  author       = {{Policy Research Institute, Ministry of Agriculture, Forestry and Fisheries}},
  title        = {Food Accessibility Map},
  year         = {2020},
  howpublished = {2005, 2010, 2015, and 2020 editions and methodology},
  url          = {https://www.maff.go.jp/primaff/seika/fsc/faccess/a_map.html},
  note         = {Accessed 30 July 2026}
}

@misc{statisticsBureau2012EconomicCensus,
  author       = {{Statistics Bureau of Japan}},
  title        = {2012 Economic Census for Business Activity: Municipality by Industry Table 11},
  year         = {2012},
  howpublished = {e-Stat database table},
  url          = {https://www.e-stat.go.jp/dbview?sid=0003090063},
  note         = {Accessed 27 July 2026}
}

@misc{statisticsBureau2016EconomicCensus,
  author       = {{Statistics Bureau of Japan}},
  title        = {2016 Economic Census for Business Activity: Municipality by Industry Table},
  year         = {2016},
  howpublished = {e-Stat database table},
  url          = {https://www.e-stat.go.jp/stat-search/database?layout=dataset&stat_infid=000031724999&statdisp_id=0003218645},
  note         = {Accessed 27 July 2026}
}

@misc{statisticsBureau2021EconomicCensus,
  author       = {{Statistics Bureau of Japan}},
  title        = {2021 Economic Census for Business Activity: Municipality by Industry Table},
  year         = {2021},
  howpublished = {e-Stat database table},
  url          = {https://www.e-stat.go.jp/dbview?sid=0004005689},
  note         = {Accessed 27 July 2026}
}

@misc{statisticsBureau2021Terms,
  author       = {{Statistics Bureau of Japan}},
  title        = {2021 Economic Census for Business Activity: Explanation of Terms},
  year         = {2021},
  url          = {https://www.stat.go.jp/english/data/e-census/2021/pdf/k_term.pdf},
  note         = {Accessed 27 July 2026}
}

@misc{japanPopulationCensus2010,
  author       = {{Statistics Bureau of Japan}},
  title        = {2010 {Population Census of Japan}},
  year         = {2010},
  howpublished = {Official census data},
  url          = {https://www.stat.go.jp/english/data/kokusei/2010/summary.html}
}

@misc{japanPopulationCensus2015,
  author       = {{Statistics Bureau of Japan}},
  title        = {{2015 Population Census of Japan}},
  year         = {2015},
  howpublished = {Official census data},
  url          = {https://www.stat.go.jp/english/data/kokusei/2015/summary.html}
}

@misc{japanPopulationCensus2020,
  author       = {{Statistics Bureau of Japan}},
  title        = {{2020 Population Census of Japan}},
  year         = {2020},
  howpublished = {Official census data},
  url          = {https://www.stat.go.jp/english/data/kokusei/2020/summary.html}
}

@misc{estat2020Mesh,
  author       = {{Statistics Bureau of Japan and e-Stat}},
  title        = {2020 Population Census: Population and Households, 500-Meter Grid, JGD2011},
  year         = {2020},
  howpublished = {Statistical GIS table T001141},
  url          = {https://www.e-stat.go.jp/gis/statmap-search?aggregateUnit=H&datum=2011&serveyId=H002005112020&statsId=T001141&toukeiCode=00200521&toukeiYear=2020&type=1},
  note         = {Survey date 1 October 2020; accessed 29 July 2026}
}

@misc{estatHabitableArea,
  author       = {{Statistics Bureau of Japan and e-Stat}},
  title        = {Social and Demographic Statistics System: B1103 Habitable Area},
  year         = {2026},
  howpublished = {e-Stat database table 0000020102},
  url          = {https://www.e-stat.go.jp/dbview?sid=0000020102},
  note         = {2010, 2015, and 2020 vintages; accessed 28 July 2026}
}

@misc{mhlwBasicSurveyWageStructure,
  author       = {{Ministry of Health, Labour and Welfare}},
  title        = {Basic Survey on Wage Structure: Prefecture-by-industry reference tables},
  year         = {2021},
  howpublished = {e-Stat reference tables},
  note         = {2012, 2016, and 2021 tables for general workers, both sexes, and all enterprise sizes; e-Stat statInfId 000016356588, 000031228838, and 000032183058; accessed 24 July 2026}
}

@misc{mlitPrefecturalLandPriceL02,
  author       = {{Ministry of Land, Infrastructure, Transport and Tourism}},
  title        = {National Land Numerical Information: Prefectural Land Price Survey Data (L02)},
  year         = {2020},
  howpublished = {National Land Numerical Information},
  note         = {2010, 2015, and 2020 vintages; accessed 24 July 2026}
}

@misc{mlitAdministrativeAreaN03,
  author       = {{Ministry of Land, Infrastructure, Transport and Tourism}},
  title        = {National Land Numerical Information: Administrative Area Data (N03)},
  year         = {2020},
  howpublished = {National Land Numerical Information},
  note         = {2020 nationwide administrative-area polygons, archive N03-20200101\_GML.zip; accessed 24 July 2026}
}

@misc{qin2026local,
      title={Local and Neighboring Food Retail Supply and Population across {Japan's} Municipalities}, 
      author={Lei Qin},
      year={2026},
      eprint={2611.02533},
      archivePrefix={arXiv},
      primaryClass={econ.GN},
      url={https://arxiv.org/abs/2611.02533}, 
}

\clearpage
\appendix
\section{Derivation of the comparative statics}\label{app:benchmark_derivation}

Define the local curvature of marginal operating cost by
\begin{equation}
\chi = \frac{N^* C_{NN}(N^* | P)}{C_N(N^* | P)} \geq 0. 
\label{eq:cost_curvature}
\end{equation}

Differentiating Equation \eqref{eq:quantity_foc} along the benchmark allocation and using Equation \eqref{eq:distance_demand_elasticity} gives 
\begin{equation}
\kappa_Q^* = - \varepsilon \kappa_D^*.
\label{eq:appendix_quantity_response}
\end{equation}

Log-differentiating Equation \eqref{eq:theory_distance} with respect to $x$ gives
\begin{equation}
\kappa_D^* = \alpha \frac{\diff \log A}{\diff x} - \beta \kappa_N^* = -\alpha - \beta \kappa_N^*. 
\label{eq:appendix_distance_response}
\end{equation}

Log-differentiating Equation \eqref{eq:establishment_foc} gives
\begin{equation*}
\frac{\diff \log C_N(N^* | P)}{\diff x} = \kappa_Q^* + \kappa_D^* - \kappa_N^*. 
\end{equation*}
Meanwhile, the left-hand side satisfies 
\begin{align*}
\frac{\diff \log C_N(N^* | P)}{\diff x} 
&= \frac{N^* C_{NN}(N^* | P)}{C_N(N^* | P)} \kappa_N^* \\
&= \frac{1}{C_N(N^* | P)} C_{NN}(N^* | P) \frac{\mathrm d N^*}{\diff x} \\
&= \frac{N^* C_{NN}(N^* | P)} {C_N(N^* | P)} \kappa_N^*. 
\end{align*}
Using Equation \eqref{eq:cost_curvature}, 
\begin{equation}
(1 + \chi) \kappa_N^* = \kappa_Q^* + \kappa_D^*. 
\label{eq:appendix_establishment_response}
\end{equation}

Substituting Equation \eqref{eq:appendix_quantity_response} into Equation \eqref{eq:appendix_establishment_response} gives
\begin{equation*}
(1 + \chi) \kappa_N^* = (1 - \varepsilon) \kappa_D^*.
\end{equation*}
Thus, 
\begin{equation*}
\kappa_N^* = \frac{1 - \varepsilon}{1 + \chi} \kappa_D^*.
\end{equation*}

Substituting this result into Equation \eqref{eq:appendix_distance_response} gives 
\begin{equation*}
\kappa_D^* = -\alpha - \beta \frac{1 - \varepsilon}{1 + \chi} \kappa_D^*.
\end{equation*}
Thus, 
\begin{equation*}
\left[ 1 + \chi + \beta (1 - \varepsilon) \right] \kappa_D^* = -\alpha (1 + \chi). 
\end{equation*}

Define 
\begin{equation*}
H = 1 + \chi + \beta (1 - \varepsilon) > 0. 
\end{equation*}
It follows that 
\begin{equation}
\kappa_D^* = -\frac{\alpha (1 + \chi)}{H} < 0. 
\label{eq:appendix_distance_solution}
\end{equation}

Using Equation \eqref{eq:appendix_establishment_response}, 
\begin{equation}
\kappa_N^* = -\frac{\alpha (1 - \varepsilon)}{H} < 0. 
\label{eq:appendix_establishment_solution}
\end{equation}

Using Equation \eqref{eq:appendix_quantity_response},
\begin{equation}
\kappa_Q^* = \frac{\alpha \varepsilon (1 + \chi)}{H} \geq 0. 
\label{eq:appendix_quantity_solution}
\end{equation}

It remains to establish the response of average labor per establishment. 
Differentiating Equation \eqref{eq:average_labor_demand} gives 
\begin{equation*}
\kappa_{\bar \ell}^* = (1 - \omega) \left( \kappa_Q^* - \kappa_N^* \right).
\end{equation*}
Equations \eqref{eq:appendix_establishment_solution} and \eqref{eq:appendix_quantity_solution} imply 
\begin{equation*}
\kappa_Q^* - \kappa_N^* = \frac{\alpha (1 + \varepsilon \chi)}{H}.
\end{equation*}
Thus, 
\begin{equation}
\kappa_{\bar\ell}^* = (1 - \omega) \frac{\alpha (1 + \varepsilon \chi)}{H} > 0. 
\label{eq:average_scale_elasticity}
\end{equation}

Equations \eqref{eq:appendix_distance_solution},
\eqref{eq:appendix_establishment_solution}, and
\eqref{eq:average_scale_elasticity}
establish Proposition \ref{prop:local_organization}. 

\end{document}